\documentclass[%
 reprint,
 amsmath,amssymb,
 aps,
prl,
]{revtex4-2}

\usepackage[normalem]{ulem}

\usepackage{graphicx}
\usepackage{dcolumn}
\usepackage{bm}
\usepackage{hyperref}
\usepackage[mathlines]{lineno}

\usepackage{braket}
\usepackage{siunitx}
\usepackage{xcolor}
\newcommand{\affiliationGSSI}{Gran Sasso Science Institute (GSSI), I-67100 L’Aquila, Italy}
\newcommand{\affiliationLNGS}{INFN, Laboratori Nazionali del Gran Sasso, I-67100 Assergi, Italy}
\newcommand{\affiliationINFNPD}{INFN, Sezione di Padova, I-35131 Padova, Italy}
\newcommand{\affiliationUNITN}{Università di Trento, Dipartimento di Fisica, I-38123 Povo, Trento, Italy}
\newcommand{\affiliationNikhef}{Nikhef, Science Park 105, 1098 XG Amsterdam, The Netherlands}

\begin{document}

\title{Continuous sensing of astigmatic mode mismatch in optical cavities}

\author{Andrea Grimaldi}
\email{Corresponding and contact author: andrea.grimaldi@pd.infn.it}
\affiliation{\affiliationINFNPD}

\author{Anna Cisamolo}
\affiliation{\affiliationUNITN}

\author{Matteo Tacca}
\affiliation{\affiliationNikhef}

\author{Antonio Perreca}
\email{Contact author: antonio.perreca@gssi.it}
\affiliation{\affiliationGSSI, \affiliationLNGS
}%

\date{\today}

\begin{abstract}
The design sensitivity of next-generation gravitational-wave detectors is mainly limited by optical losses. While spherical mode-mismatch diagnostics are well-established, continuous sensing of astigmatic aberrations is still an unresolved challenge, leaving a significant gap in fully estimating mismatch losses. We demonstrate that the heterodyne detection of the amplitudes of second-order Hermite-Gaussian modes provides a unique and exhaustive probe for astigmatic mismatch. We experimentally demonstrate a linear quasi-static response to astigmatic mismatch with a residual-based resolution corresponding to an equivalent power-loss scale below 0.01\% near the matched condition, establishing a basis for continuous monitoring and future active wavefront control in gravitational-wave observatories.
\end{abstract}

\maketitle

\section*{Introduction}
\label{sec:Intro}
Resonant cavities play a central role in terrestrial gravitational-wave detectors such as Virgo~\cite{Acernese2015}, LIGO~\cite{Aasi2015}, and KAGRA~\cite{Akutsu2019}. Their performance depends critically on how efficiently the incident beam couples to the resonant optical mode. High coupling efficiency is required to maximize the circulating power, to enhance the interaction between light and the gravitational wave, and to preserve the benefit of frequency-dependent squeezing~\cite{Kwee2014}, thereby improving detector sensitivity~\cite{Goodwin-Jones:24}. One of the main limitations to the coupling efficiency of optical cavities is mode mismatch, which occurs when the injected beam does not match the spatial shape of the cavity resonant mode. In next-generation observatories, such as Einstein Telescope in Europe~\cite{Punturo_2010} and Cosmic Explorer in the U.S.~\cite{evans2021horizonstudycosmicexplorer}, the requirements on mode matching are becoming increasingly stringent. For the Einstein Telescope and Cosmic Explorer reference designs targeting 10 dB of detected squeezing, the overall effect of mode mismatch should remain below approximately 1\% ~\cite{Goodwin-Jones:24}. Current gravitational-wave detectors still report residual mode mismatch at the level of several percent, with unmonitored deterioration during the scientific run~\cite{PhysRevD.111.062002}. 

The mismatch is commonly treated as symmetric around the propagation axis and described only by the size and position of the beam waist~\cite{Anderson1984}. In real optical systems, however, this symmetry can be broken by imperfect optical components, thermal effects, or reflections in folded layouts. These effects can make the beam focusing differently along two transverse directions~\cite{Kochkina2013}. This aberration is commonly referred to as astigmatism and it gives rise to an additional contribution to the mode mismatch, which is not directly addressed by spherical approaches. Several techniques have been proposed to monitor mode mismatch in optical systems, including radio-frequency beam-shape sensing~\cite{Ciobanu2020,Goodwin-Jones:23}, bullseye photodiodes~\cite{Mueller2000}, and mode-converter telescopes~\cite{Magana-Sandoval2019a}. These approaches provide error signals for spherical mode mismatch. However, reducing this component alone does not generally eliminate the astigmatic contribution and therefore cannot guarantee fully optimized optical coupling.

In this paper, we show that astigmatic mode mismatch in optical cavities can be probed through heterodyne detection of the second-order Hermite–Gaussian modes of the reflected field. An astigmatic Gaussian beam can be decomposed into the second-order Laguerre-Gauss mode, $\text{LG}_{10}$, and the second-order Hermite-Gauss modes, $HG_{11}^{45}$ and $HG_{11}$, whose amplitudes encode the asymmetry and orientation of the astigmatic wavefront. Based on this observation, we develop a heterodyne sensing scheme using quadrant photodiodes (QPDs) to measure the amplitudes of these modes. We demonstrate a linear response to the differential waist-position mismatch at fixed astigmatic-axis orientation, with a residual-based resolution of $\delta \eta \simeq 0.006$. Unlike procedures such as beam-profiling or longitudinal scans of the cavities~\cite{VirgoCollaboration:25} which do not allow detector operations, the proposed readout uses the reflected optical field and the RF sidebands employed for cavity locking to obtain an astigmatic error signal while the cavity remains resonant. This provides a basis for continuous in-situ monitoring and the development of active mode-matching control.

\section*{Astigmatic mode mismatch in cavity eigenmodes}
\label{sec:theory}

\begin{figure*}
\includegraphics{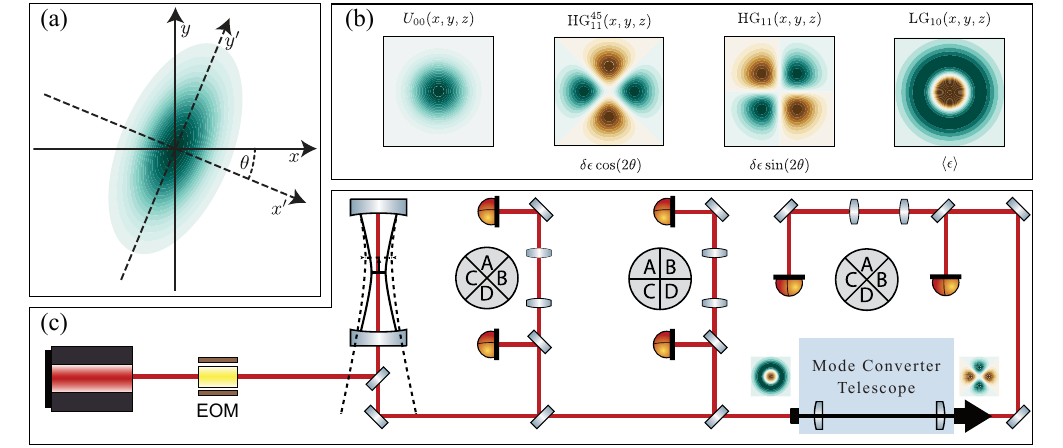}
\caption{Astigmatic mode-mismatch model and sensing scheme.
(a) Intensity profile of an orthogonally astigmatic Gaussian beam. The elliptical profile defines the internal reference system $\{x', y'\}$ rotated by angle $\theta$ with respect to the reference frame $\{x, y\}$
(b) Decomposition of astigmatic field into the cavity eigenmodes. Green indicates positive amplitude, Brown indicates negative amplitude. The astigmatic profile is decomposed into the fundamental mode $\text{U}_{00}$ resonant with the cavity, the astigmatic mismatch contribution,  $\text{HG}_{11}$ and $\text{HG}_{11}^{45}$, and the spherical mismatch contribution,  $\text{LG}_{10}$.
(c) Heterodyne sensing scheme. The input beam is phase-modulated by an electro-optic modulator (EOM) and coupled to a linear cavity. The reflected beam is routed to the detection system, where QPDs aligned in the $\oplus$ and $\otimes$ orientations measure the amplitudes of $\text{HG}_{11}$ and $\text{HG}_{11}^{45}$, respectively. The spherical mismatch is measured with the mode-converter-based scheme of Ref.~\cite{Magana-Sandoval2019a}.}\label{fig:HOMamplitude}
\end{figure*}

The resonant condition of an optical cavity defines a discrete set of transverse eigenmodes. Any input field interacts with the cavity only through its projection onto this modal basis. When the input beam is perfectly matched to the cavity fundamental mode, the coupling is entirely described by the resonant $\text{U}_{00}$ component. If the input beam shape differs from the cavity eigenmode, part of its amplitude is scattered into higher-order modes. This effect is referred to as mode mismatch.

The most common form of astigmatism is the orthogonal case, in which the beam has an elliptical transverse profile whose principal axes remain fixed as the beam propagates. Its beam profile, shown in Fig.~\ref{fig:HOMamplitude}(a), is described as the product of two separable one-dimensional Gaussian components, aligned with the ellipse axes $\{x',y'\}$~\cite{Hodgson1997}:
\begin{gather}
\begin{split}
        \Psi^{\text{(oa)}}(x',y',z)=u_{0,x'}(x',z&|w_{0,x'}, z_{0,x'})\times\\&u_{0,y'}(y',z|w_{0,y'}, z_{0,y'}),
\end{split}
    \label{eq:SAGaus}
\end{gather}
where each component is characterized by its own waist size $w_{0,\tau}$ and waist position $z_{0,\tau}$, with $\tau\in\{x',y'\}$. Together with the orientation angle $\theta$ of the principal axes with respect to the reference frame, $\{x,y\}$, these quantities fully determine the geometry of the astigmatic beam.

The cavity fundamental mode can be described in the same separable form. For a linear cavity, however, the transverse eigenmodes are symmetric around the propagation axis, so that the resonant mode is characterized by identical waist sizes and identical waist positions along the two transverse directions. Defining the cavity waist size and waist position by $\hat w_0$  and $\hat z_0$, the cavity eigenmodes can be written as
\begin{gather}
    U_{nm}(x',y',z)=u_{n,x'}(x',z|\hat w_0,\hat z_0)\,u_{m,y'}(y',z|\hat w_0,\hat z_0).
\end{gather}

Within this description, the mismatch between an orthogonally astigmatic beam and a linear cavity is fully specified by five real parameters: $\theta$ describes the ellipse orientation;  $(\beta,\gamma)$  describe the average, or spherical, mismatch:
\begin{gather}
    \beta=\frac{\delta w_{0,x'}+\delta w_{0,y'}}{2\hat w_0},
    \qquad
    \gamma=\frac{\delta z_{0,x'}+\delta z_{0,y'}}{4\hat z_R};
    \label{eq:ParmMMSpher}
\end{gather}
and $(\alpha,\eta)$ describe the differential, or astigmatic, mismatch:
\begin{gather}
    \alpha=\frac{\delta w_{0,x'}-\delta w_{0,y'}}{2\hat w_0},
    \qquad
    \eta=\frac{\delta z_{0,x'}-\delta z_{0,y'}}{4\hat z_R},
    \label{eq:ParmMMAstig}
\end{gather}
defining $\hat z_R=\pi \hat w_0^2/\lambda$,  $\delta w_{0,\tau} = w_{0,\tau} -\hat w_0$, and $\delta z_{0,\tau} = z_{0,\tau} -\hat z_0$.

In the small-mismatch regime, $\{\beta,\gamma,\alpha,\eta\} \ll 1$,  the input field can be expanded to first order around the cavity fundamental mode. The resulting field decomposition, Fig.~\ref{fig:HOMamplitude} (b), can be written in the reference frame $\{x,y\} = \{x'\cos(\theta)-y'\sin(\theta), y'\cos(\theta)+x'\sin(\theta)\}$ as
\begin{widetext}
\begin{gather}
\Psi^\text{(oa)}(x,y,z) = U_{00}(x,y,z)  + \epsilon \, \text{LG}_{10}(x,y,z) + 
\Delta \epsilon \left( \cos(2\theta) \,\text{HG}_{11}^{45}(x,y,z)   + \sin(2\theta) \,\text{HG}_{11}(x,y,z) \right)
 \label{eq:wideeq}
\end{gather}
\end{widetext}
where $\epsilon=\beta+i\gamma$ and $\Delta\epsilon=\alpha+i\eta$ are the amplitudes of the spherical and the astigmatic contributions. 
Eq.~\eqref{eq:wideeq} shows that the spherical mismatch is encoded in the Laguerre-Gauss mode $\text{LG}_{10}$ amplitude~\cite{Anderson1984}, while the astigmatic mismatch is mapped onto the amplitudes of two Hermite-Gauss modes: one aligned with the lab reference system, $\text{HG}_{11}$, and the other rotated by \ang{45}, $\text{HG}_{11}^{45}$. The relative weight of these two terms is set by the orientation of the astigmatic axes with respect to the reference frame, $\theta$.
See End Matter for more details on the intermediate algebra. 

Within this small-mismatch description, the fraction of incident power not coupled to the cavity fundamental mode is $L_{\mathrm{mm}}\simeq|\epsilon|^2+|\Delta\epsilon|^2=\beta^2+\gamma^2+\alpha^2+\eta^2$. Thus, even when the spherical mismatch is eliminated, $\beta=\gamma=0$, astigmatism contributes a residual loss $\alpha^2+\eta^2$. Measuring the spherical component alone therefore does not establish complete mode matching.

\section*{Heterodyne Detection}
\label{sec:DetectionScheme}

The astigmatic mismatch parameters introduced in Eq.~\eqref{eq:ParmMMAstig} can be measured by heterodyne detection of the second-order mode amplitudes of the cavity reflection. The full setup is reported in Fig.~\ref{fig:HOMamplitude}(c). In this section, we focus on the astigmatic contribution associated with the $\text{HG}_{11}$ and $\text{HG}_{11}^{45}$ components. The detection of the spherical contribution based on the mode-converter technique is discussed in Ref.~\cite{Magana-Sandoval2019a}.
    
The heterodyne optical local oscillator is provided by phase modulation at frequency $\Omega$, which generates sidebands proportional to $\,U_{00}e^{\pm i\Omega t}$. The carrier field is kept resonant with the cavity fundamental mode. The reflected field is then directed to the wavefront-sensing scheme where the second-order carrier modes beat with the fundamental sidebands.

The interference terms associated with $\text{HG}_{11}$ and  $\text{HG}_{11}^{45}$ exhibit a characteristic four-lobed spatial profile with alternating signs. By choosing the orientation of the quadrant photodiode (QPD), the detector can be made sensitive to one of these patterns while rejecting the others. A QPD aligned with the reference frame, denoted by $\oplus$, is sensitive to the $\text{HG}_{11}U_{00}^*$ beat term and rejects $\text{HG}_{11}^{45}U_{00}^*$. Conversely, a QPD rotated by \ang{45}, denoted by $\otimes$, is sensitive to $\text{HG}_{11}^{45}U_{00}^*$ and rejects $\text{HG}_{11}U_{00}^*$.

Each QPD generates four signals $\{S_A, S_D, S_B, S_C\}$ which are combined as $S_{mm}=S_A+S_D-S_B-S_C$ to select the four-lobed astigmatic pattern while suppressing other contributions. After demodulation at frequency $\Omega$, the two mode matching signals are
\begin{gather}
\begin{split}
S_{mm}^{\otimes}\left(\Delta \psi\right) \propto \cos(2\theta)\big[ \Re(\Delta \epsilon)&\cos(2\Delta \psi)
\\ &+ \Im(\Delta \epsilon)\sin(2\Delta \psi)\big],
\end{split} \label{eq:Signx}\\
\begin{split}
S_{mm}^{\oplus}\left(\Delta \psi\right) \propto \sin(2\theta)\big[\Re(\Delta \epsilon)&\cos(2\Delta \psi) 
\\&+ \Im(\Delta \epsilon)\sin(2\Delta \psi)\big].
\end{split}
\label{eq:Sign+}
\end{gather}
in which, $\Delta\psi$ is the Gouy phase accumulated between the cavity waist and the detector. The signals reported in Eqs ~\eqref{eq:Signx} and ~\eqref{eq:Sign+} are linear combinations of
\begin{equation}
\begin{aligned}
\alpha_{\otimes}  = \alpha\cos(2\theta) \\
\eta_{\otimes} = \eta \cos(2\theta) 
\end{aligned}
\quad
\begin{aligned}
\alpha_{\oplus} = \alpha\sin(2\theta)\\
\eta_{\oplus}= \eta \sin(2\theta)
\end{aligned}
\end{equation}
in which $\alpha=\Re(\Delta \epsilon)$ and $\eta=\Im(\Delta \epsilon)$. These parameters represent the projection of the astigmatic degree of freedom onto the amplitude of the detectable Hermite-Gauss mode.

The detection scheme is reported in Fig.~\ref{fig:HOMamplitude}(c) and requires four separate QPD detectors, two in $\otimes$ configuration and two in $\oplus$ configuration, at their respective Gouy phase offsets. The detection scheme can be written as $\textbf{S} = \textit{G} \textbf{v}$, in which $\textbf{S} = \left( \tilde{S}_{1}^{\otimes}\,\,\tilde{S}_{2}^{\otimes}\,\,\tilde{S}_{1}^{\oplus}\,\,\tilde{S}_{2}^{\oplus}\right)^{\mathbb{T}}$
is the vector of gain-normalized QPD signals, $\textbf{v} = \left( \alpha_{\otimes}\,\,\eta_{\otimes}\,\,\alpha_{\oplus}\,\,\eta_{\oplus}\,\,\right)^\mathbb{T}$ is the  vector of projected parameters; and 
\begin{equation}
    \textit{G} = 
    \begin{pmatrix}
        \cos\left(2\Delta\psi^{\otimes}_{1}\right) & \sin\left(2\Delta\psi^{\otimes}_1\right) & 0 & 0 \\
        \cos\left(2\Delta\psi^{\otimes}_2\right) & \sin\left(2\Delta\psi^{\otimes}_2\right) & 0 & 0 \\
        0& 0 & \cos\left(2\Delta\psi^{\oplus}_1\right) & \sin\left(2\Delta\psi^{\oplus}_1\right) \\
        0& 0 & \cos\left(2\Delta\psi^{\oplus}_2\right) & \sin\left(2\Delta\psi^{\oplus}_2\right)
    \end{pmatrix}
\end{equation} 
is the sensing matrix. The matrix is degenerate when either $\left(\Delta\psi^{\otimes}_{1}-\Delta\psi^{\otimes}_{2}\right)$ or $\left(\Delta\psi^{\oplus}_{1}-\Delta\psi^{\oplus}_{2}\right)$ is an integer multiple of $\pi/2$. Each two-channels block is orthogonal when its Gouy-phase separation is an odd multiple of $\pi/4$.

An optimal detection configuration is obtained by placing the first QPD of each pair at 
$\Delta\psi^{\otimes}_{1} = \Delta\psi^{\oplus}_{1} = 0$ and the second at $\Delta\psi^{\otimes}_{2} = \Delta\psi^{\oplus}_{2} = \pi/4$.

\section*{Numerical validation}
\label{sec:FinesseSimulation}

A first validation of Eqs.~\eqref{eq:Sign+} and \eqref{eq:Signx} is performed via numerical simulations using \emph{Finesse 3} \cite{Finesse2025}. A model of a resonant Fabry–Pérot cavity is implemented, in which the input beam parameters are systematically varied as a function of the mode-mismatch coefficients $\beta$, $\gamma$, $\alpha$ and $\eta$.
The reflected field is measured using a custom Finesse photodiode, numerically defined to reproduce the symmetry properties of a QPD. See End Matter for more details.

\begin{figure}[ht]
\includegraphics[width=\columnwidth]{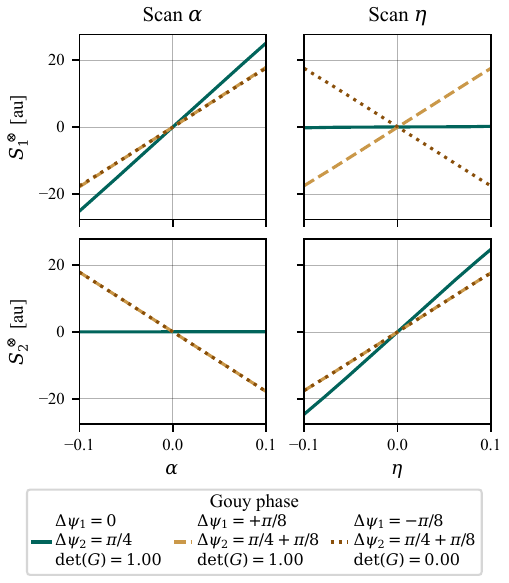}%
\caption{Simulated response of two QPDs to the astigmatic mismatch parameters $\alpha$ and $\eta$ for three Gouy-phase configurations. For $\Delta\psi_{1}=0$ and $\Delta\psi_{2}=\pi/4$ (green continuous curve), the sensing matrix is diagonal and the two parameters are independently measured. For $\Delta\psi_{1}=\pi/8$ and $\Delta\psi_{2}=3\pi/8$ (light brown dashed curve), the matrix remains orthogonal, but both QPDs respond to linear combinations of $\alpha$ and $\eta$. For $\Delta\psi_{1}=-\pi/8$ and $\Delta\psi_{2}=3\pi/8$ (dark brown dotted curve), the sensing matrix is singular and the two parameters cannot be independently reconstructed.}
\label{fig:eta_alpha_scans}
\end{figure}

To investigate the complementary astigmatic quadratures, we used two $\otimes$ QPD readouts at different Gouy phase positions, $\Delta\psi_{1}$ and $\Delta\psi_{2}$. We independently varied $\alpha$ and $\eta$, while keeping $\theta$ constant at zero. We simulated both detector outputs, allowing the two-channel sensing response and the corresponding cross-coupling to be evaluated. The simulation results are reported in Fig.~\ref{fig:eta_alpha_scans} for three different Gouy-phase configurations. (1) In the ideal configuration, the two QPDs are placed at $\Delta\psi_{1}=0$ and $\Delta\psi_{2}=\pi/4$. The sensing matrix is diagonalized and each detector responds linearly only to the corresponding degree of freedom: QPD1 to $\alpha$, QPD2 to $\eta$; (2) In the intermediate configuration, the QPDs are placed at $\Delta\psi_{1}=\pi/8$ and $\Delta\psi_{2}=\pi/4+\pi/8$. The sensing matrix remains orthogonal and invertible, with $\Delta\psi_{1}-\Delta\psi_{2} = -\pi/4$, but the sensing basis is rotated with respect to $(\alpha,\eta)$, so both QPDs respond to linear combinations of the two parameters. (3) A degenerate case is obtained by placing $\Delta\psi_{1}=-\pi/8$ and $\Delta\psi_{2}=\pi/4+\pi/8$. The sensing matrix is singular, $\Delta\psi_{1}-\Delta\psi_{2} = -\pi/2$, and the two mismatch parameters therefore cannot be independently reconstructed.

The same simulation framework was used to validate the single QPD measurement. In this case, we considered only a photodiode positioned such that $\Delta\psi=\pi/4$. The results are reported in Fig.~\ref{fig:OpticalSetup}. In simulation (a), the dependence of the signal on the rotation angle $\theta$ is investigated. We exploit the equivalence between rotating the detector and rotating the principal axes of the intensity profile. The analysis is implemented by defining a set of detectors rotated in steps of $10^\circ$ from $-20^\circ$ to $200^\circ$. We set $\eta=-10\%$, and $\beta=\gamma=\alpha=0$ and we simulate the signal generated by the astigmatic mismatch. Each simulation result is represented as square marker in (a). The resulting signal exhibits a sinusoidal behavior with $\pi$ periodicity, in agreement with analytical predictions. In simulations (b) and (c), the linearity of the signal with respect to $\eta$ is verified. Varying $\eta$ in the range [-10\%, 10\%] with all other parameters set to zero and $\theta=0^\circ$, the resulting signal shows a clear linear dependence. Conversely, setting $\eta=0$ and varying $\beta$, $\gamma$ and $\alpha$ individually yields a null signal. This confirms that, at the chosen Gouy phase, the QPD is selectively sensitive only to variations in $\eta$.

\section*{Experimental validation}
\label{sec:ExperimentalDemonstration}

\begin{figure*}
\includegraphics{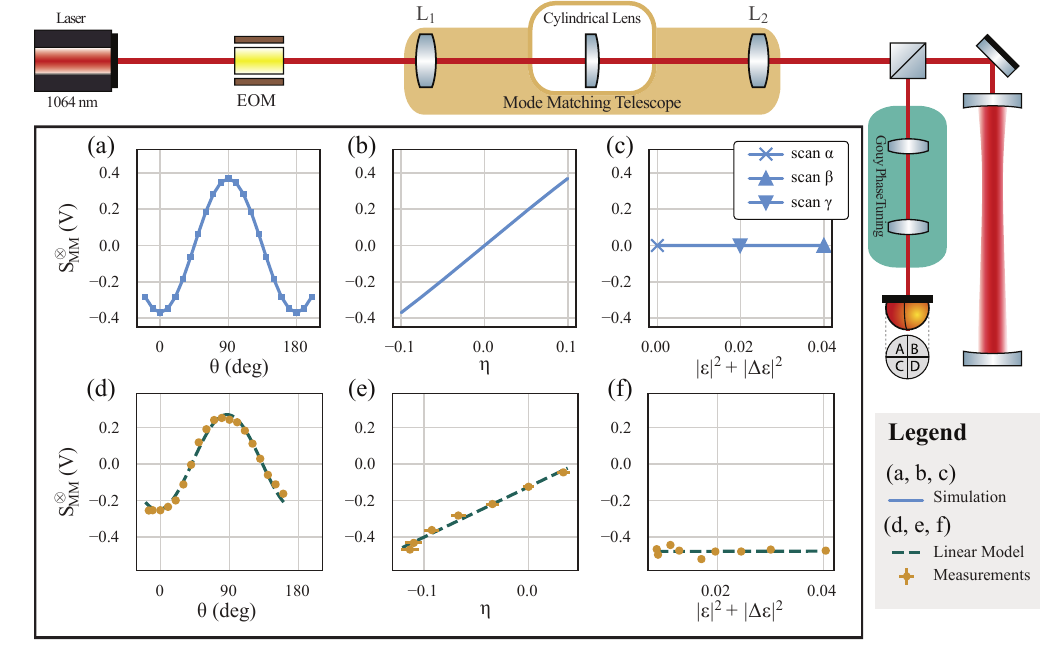}%
\caption{Optical setup used for the validation of the astigmatic mode-matching sensing scheme, together with the corresponding simulation and experimental results. A linear cavity is kept resonant with an optical beam. Experimentally, the shape of the input beam is manipulated using an astigmatic telescope composed of three lenses: two spherical lenses and one cylindrical lens. The first row reports the simulation results, while the second row reports the corresponding experimental measurements. Figs.~(a) and (d): $S_{mm}$ as a function of the ellipse orientation angle, $\theta$. Figs.~(b) and (e): $S_{mm}$ as a function of the differential waist-position mismatch, $\eta = (\delta z_{0,x'} - \delta z_{0,y'})/(4\hat{z}_{R})$. Figs.~(c) and (f): $S_{\rm mm}$ as a function of the mismatch-induced power loss, $|\epsilon|^2+|\Delta\epsilon|^2$. In (c), the simulation is performed with $\eta=0$, yielding a null response when $\beta$, $\gamma$, or $\alpha$ are individually varied. In (f), the experimental scan is performed while $\eta$ is held approximately constant at a nonzero value; the measured signal remains approximately constant.}
\label{fig:OpticalSetup}
\end{figure*}

The sensing principle is experimentally validated with a simplified single-channel implementation based on one QPD. A Gaussian beam at 1064~nm, phase-modulated to generate a longitudinal locking error signal~\cite{Black2001} and to provide the heterodyne optical local oscillator, is injected into an 85~cm-long linear cavity kept resonant with the carrier field.
Astigmatism is introduced in the input beam by a three-lens astigmatic telescope composed of two spherical lenses with a cylindrical one mounted in the middle. The three-lens telescope is able to generate an elliptical beam profile and to vary the orientation of its principal axes. 

The mismatch parameters defined in Eq.~\eqref{eq:ParmMMAstig} are independently estimated from beam-profile measurements. A calibrated CCD camera is placed at different longitudinal positions inside the cavity.  At each position, the transverse beam radii along the two principal axes are measured. The resulting $w_{x'}(z)$ and $w_{y'}(z)$ datasets are fitted using the Gaussian-beam propagation law to reconstruct the beam parameters. During these measurements, the camera intercepts the beam, preventing the establishment of a resonant circulating field. The recorded profiles therefore correspond to the single-pass beam propagating inside the cavity, and are used to estimate $\eta$ and calibrate the telescope actuation. Further details are provided in the End Matter. We verify that the three-lens configuration provided sufficient actuation to test the astigmatic sensing principle as a function of the differential waist-position parameter $\eta$, while $\theta$ remains the only degree of freedom that could be tuned independently.

Based on this characterization, a QPD aligned in the $\otimes$ orientation is installed at a Gouy phase $\Delta\psi = \pi/4$ to maximize the sensitivity to the contribution proportional to $\eta\cos(2\theta)$. The measurement campaign was designed as a validation of three main properties: (i)sinusoidal dependence on the astigmatic orientation $\theta$; (ii) linearity  and (iii) specificity in the astigmatic parameter $\eta$. Three measurements are shown in Fig.~\ref{fig:OpticalSetup}.

In measurement (d), the telescope is adjusted to introduce a measurable astigmatic mismatch, $|\Delta\epsilon|^2 \neq 0 $, and the signal is recorded as a function of the ellipse orientation angle, $\theta$. The measured response shows a sinusoidal dependence with period $\pi$, consistent with the expected $\cos(2\theta)$ behavior. 
In measurement (e), the cylindrical lens is rotated to align the astigmatic axes with the detector, and the telescope is used to linearly scan the differential waist-position parameter $\eta$. For each point, $\eta$ is estimated independently from beam-profile measurements inside the cavity. The measured signal shows a linear dependence on $\eta$, together with a nonzero offset.  Possible contributions to the observed offset include residual alignment and detector-centering errors, gain imbalance between the QPD quadrants, deviations from the nominal Gouy phase, residual higher-order spatial-mode content, and uncertainties in the beam-profile calibration. A quantitative separation of these contributions would require dedicated measurements and is beyond the scope of the present experiment. The residual analysis gives an estimated resolution of $\delta\eta\simeq0.006$. This value is obtained from the residual scatter around the quasi-static linear calibration and therefore characterizes the resolution of the $\eta$ readout rather than a directly measured minimum detectable total optical loss. Near the matched condition, the small-mismatch relation $L_{\eta}\simeq\eta^2$, combined with Gaussian error propagation, converts this parameter resolution into an equivalent power-loss resolution of approximately $\delta L \simeq \sqrt{2}(\delta\eta)^2\simeq 5.1 \times10^{-5}$, below $0.01\%$.  For reference, allocating a 1\% total mismatch budget equally among four mismatch parameters limits the contribution from differential waist-position mismatch to $|\eta|\lesssim\sqrt{0.25\%}\approx0.05$, approximately a factor of eight higher than the reported resolution.
In measurement (f), the telescope calibration is used to identify a set of lens positions for which $\eta$ remains approximately constant while the overall mismatch is varied.
We record it for different values of the power scattered into the second-order modes, estimated as $P_{2} / P_{0} = |\epsilon|^2 + |\Delta \epsilon |^2$, in which $P_{n}$ is the cavity transmitted power when the $n$th-order mode is resonant.  In this case, the sensor output remains approximately constant, showing the specificity of the readout to the targeted astigmatism in the waist position, $\eta$.

The present experiment validates a single sensing channel; simultaneous experimental implementation and characterization of the complementary multi-channel readout will be addressed in future work.

\section*{Conclusion}

In this work, we have demonstrated that a complete description of mode mismatch requires distinguishing between spherical and astigmatic contributions in the second-order spatial-mode content of the cavity-reflected field. By deriving the modal decomposition of an orthogonally astigmatic beam, we showed that the spherical component is encoded in the $\text{LG}_{10}$ mode, whereas the astigmatic degrees of freedom are encoded in the $\text{HG}_{11}$ and $\text{HG}_{11}^{45}$ modes.

This distinction extends mode-mismatch sensing beyond established bullseye-photodiode, RF beam-shape, and mode-converter techniques, which sense the $\text{LG}_{10}$ component and are therefore limited to cylindrically symmetric mismatch. Our heterodyne wavefront-sensing scheme isolates the $\text{HG}_{11}$ and $\text{HG}_{11}^{45}$ modes using conventional quadrant photodiodes. Simulations and experimental measurements confirm the predicted sinusoidal dependence on the astigmatic angle and linear quasi-static response to the differential waist-position mismatch, with an estimated residual-based resolution of $\delta\eta \simeq 0.006$.

These results validate a sensing baseline compatible with the stringent requirements of current and future gravitational-wave observatories. Following the approach implemented in Advanced Virgo Plus for spherical mode matching of frequency-dependent squeezing~\cite{Goodwin-Jones:24}, the astigmatic detection scheme could be implemented in reflection from the filter cavity and the output mode cleaner (OMC). Its impact on the optical layout would be minimal, as it could be integrated by extending the angular-sensing setup based on QPDs~\cite{Anderson1984}.  The $HG_{11}$ amplitude could be detected using the angular-sensing QPDs by adjusting their Gouy-phase separation to provide sensitivity to both the $HG_{11}$ and $HG_{01/10}$ quadratures, while detecting $HG_{11}^{45^\circ}$ would require only two additional QPDs rotated by $45^\circ$. The astigmatic signals would complement the spherical mode-matching and alignment sensors. Practical cross-couplings arising from detector miscentering, optical imperfections, residual alignment, and Gouy-phase errors would have to be included in the detector sensing matrix.

Since mode-matching drifts are slow, and the thermal actuators used for their correction in current detectors operate with unity-gain frequencies of order 1–20 mHz~\cite{Goodwin-Jones:24}, the quasi-static calibration presented here provides a sensing principle for continuous in-situ monitoring of astigmatic mode mismatch in gravitational-wave interferometers. However, a fully real-time implementation of adaptive mode-matching control requires further investigation. The quasi-static signal calibration should be extended to the dynamic regime, and the detector bandwidth should be properly characterized. Moreover, suitable astigmatic wavefront-control devices must be designed. Actuation in the Advanced LIGO output chain has previously been studied using thermal and wavefront-control elements in the path between the signal-recycling cavity and the OMC~\cite{PhysRevD.101.102005}. That study considered spherical de-focus and radius-of-curvature correction and found the actuation requirements to be compatible with demonstrated technologies. This strategy can be extended to the astigmatic mismatch by targeting the projected parameters $[(\eta_{\otimes},\alpha_{\otimes}),(\eta_{\oplus},\alpha_{\oplus})]$.

\section*{Data Availability Statement}
The data that support the findings of this article are available from the corresponding author upon reasonable request.

\section*{acknowledgments}
The authors gratefully acknowledge the financial support of the Trento Institute for Fundamental Physics and Applications (TIFPA) and of the University of Trento. The authors are grateful to the Dutch National Institute for Atomic Physics (Nikhef) for supplying the quadrant photodiode used for the experimental validation and the Padua section of the Italian National Institute of Nuclear Physics (INFN) for hosting the experiment in their laboratories.

\section*{Author Contributions}
A.G.: Methodology (analytical modeling and detection scheme), Formal analysis, Investigation, Data curation, and Writing -- original draft. 
A.C.: Methodology (simulation protocol), Software, Formal analysis, and Writing -- review and editing. 
M.T.: Resources and Writing -- review and editing. 
A.P.: Conceptualization, Supervision, Project administration, and Writing -- review and editing. 
All authors contributed to the interpretation of the results and approved the final manuscript.

\bibliography{library}

@article{Acernese2015,
    title        = {
        Advanced Virgo: a second-generation interferometric gravitational wave
        detector
    },
    author       = {Acernese, F and Agathos, M and Agatsuma, K and Aisa, D and others},
    year         = 2014,
    month        = {dec},
    journal      = {Classical and Quantum Gravity},
    publisher    = {IOP Publishing},
    volume       = 32,
    number       = 2,
    pages        = {024001},
    doi          = {10.1088/0264-9381/32/2/024001}
}

@article{Aasi2015,
    title        = {Advanced LIGO},
    author       = {
        The LIGO Scientific Collaboration and Aasi, J and Abbott, B P and
        Abbott, R and others
    },
    year         = 2015,
    month        = {mar},
    journal      = {Classical and Quantum Gravity},
    publisher    = {IOP Publishing},
    volume       = 32,
    number       = 7,
    pages        = {074001},
    doi          = {10.1088/0264-9381/32/7/074001}
}

@article{Akutsu2019,
    title        = {KAGRA: 2.5 generation interferometric gravitational wave detector},
    author       = {Akutsu, T. and Ando, M. and Arai, K. and Arai, Y. and others},
    year         = 2019,
    month        = {Jan},
    day          = {01},
    journal      = {Nature Astronomy},
    volume       = 3,
    number       = 1,
    pages        = {35--40},
    doi          = {10.1038/s41550-018-0658-y},
    issn         = {2397-3366}
}

@article{Goodwin-Jones:24,
    title        = {
        Transverse mode control in quantum enhanced interferometers: a review
        and recommendations for a new generation
    },
    author       = {
        Aaron W. Goodwin-Jones and Ricardo Cabrita and Mikhail Korobko and
        Martin Van Beuzekom and others
    },
    year         = 2024,
    month        = {Feb},
    journal      = {Optica},
    publisher    = {Optica Publishing Group},
    volume       = 11,
    number       = 2,
    pages        = {273--290},
    doi          = {10.1364/OPTICA.511924}
}

@article{Kwee2014,
    title        = {
        {Decoherence and degradation of squeezed states in quantum filter
        cavities}
    },
    author       = {Kwee, P. and Miller, J. and Isogai, T. and others},
    year         = 2014,
    journal      = {Physical Review D - Particles, Fields, Gravitation and Cosmology},
    volume       = 90,
    number       = 6,
    pages        = {1--12},
    doi          = {10.1103/PhysRevD.90.062006},
    issn         = 15502368
}

@article{Punturo_2010,
    title        = {
        The Einstein Telescope: a third-generation gravitational wave
        observatory
    },
    author       = {Punturo, M and Abernathy, M and Acernese, F and Allen, B and others},
    year         = 2010,
    month        = {sep},
    journal      = {Classical and Quantum Gravity},
    volume       = 27,
    number       = 19,
    pages        = 194002,
    doi          = {10.1088/0264-9381/27/19/194002}
}

@misc{evans2021horizonstudycosmicexplorer,
    title        = {
        A Horizon Study for Cosmic Explorer: Science, Observatories, and
        Community
    },
    author       = {
        Matthew Evans and Rana X Adhikari and Chaitanya Afle and Stefan W.
        Ballmer and others
    },
    year         = 2021,
    archiveprefix = {arXiv},
    primaryclass = {astro-ph.IM}
}

@article{Anderson1984,
    title        = {{Alignment of resonant optical cavities}},
    author       = {Anderson, Dana Z.},
    year         = 1984,
    month        = {sep},
    journal      = {Applied Optics},
    volume       = 23,
    number       = 17,
    pages        = 2944,
    doi          = {10.1364/AO.23.002944},
    isbn         = {0891242414},
    issn         = {0003-6935}
}

@article{Kochkina2013,
    title        = {
        {Modeling of the general astigmatic Gaussian beam and its propagation
        through 3D optical systems}
    },
    author       = {Kochkina, Evgenia and Wanner, Gudrun and Schmelzer, Dennis and others},
    year         = 2013,
    month        = {aug},
    journal      = {Applied Optics},
    volume       = 52,
    number       = 24,
    pages        = 6030,
    doi          = {10.1364/AO.52.006030},
    issn         = {1559-128X}
}

@article{Ciobanu2020,
    title        = {
        {Mode matching error signals using radio-frequency beam shape
        modulation}
    },
    author       = {Ciobanu, A. A. and Brown, D. D. and Veitch, P. J. and others},
    year         = 2020,
    month        = {nov},
    journal      = {Applied Optics},
    volume       = 59,
    number       = 31,
    pages        = 9884,
    doi          = {10.1364/AO.404646},
    issn         = {1559-128X},
    archiveprefix = {arXiv},
    arxivid      = {2008.05839}
}

@article{Goodwin-Jones:23,
    title        = {Single and coupled cavity mode sensing schemes using a diagnostic field},
    author       = {
        Aaron W. Goodwin-Jones and Haochen Zhu and Carl Blair and Daniel D.
        Brown and others
    },
    year         = 2023,
    month        = {Oct},
    journal      = {Opt. Express},
    publisher    = {Optica Publishing Group},
    volume       = 31,
    number       = 21,
    pages        = {35068--35085},
    doi          = {10.1364/OE.502911}
}

@article{Mueller2000,
    title        = {
        {Determination and optimization of mode matching into optical cavities
        by heterodyne detection}
    },
    author       = {Mueller, Guido and Shu, Qi-ze and Adhikari, Rana and others},
    year         = 2000,
    month        = {feb},
    journal      = {Optics Letters},
    volume       = 25,
    number       = 4,
    pages        = 266,
    doi          = {10.1364/OL.25.000266},
    issn         = {0146-9592}
}

@article{Magana-Sandoval2019a,
    title        = {
        {Sensing optical cavity mismatch with a mode-converter and quadrant
        photodiode}
    },
    author       = {
        Maga{\~{n}}a-Sandoval, Fabian and Vo, Thomas and Vander-Hyde, Daniel
        and others
    },
    year         = 2019,
    month        = {nov},
    journal      = {Physical Review D},
    volume       = 100,
    number       = 10,
    pages        = 102001,
    doi          = {10.1103/PhysRevD.100.102001},
    issn         = {2470-0010}
}

@inbook{Hodgson1997,
    title        = {Wave Optics},
    author       = {Hodgson, Norman and Weber, Horst},
    year         = 1997,
    booktitle    = {Optical Resonators: Fundamentals, Advanced Concepts and Applications},
    publisher    = {Springer London},
    address      = {London},
    pages        = {53--113},
    doi          = {10.1007/978-1-4471-3595-1_3},
    isbn         = {978-1-4471-3595-1}
}

@software{Finesse2025,
    title        = {FINESSE},
    author       = {
        Brown, Daniel David and Freise, Andreas and Cao, Huy Tuong and Ciobanu,
        Alexei and others
    },
    year         = 2025,
    month        = mar,
    publisher    = {Gitlab},
    doi          = {10.5281/zenodo.12662017},
    version      = {3.0a32}
}

@article{Black2001,
    title        = {{An introduction to Pound–Drever–Hall laser frequency stabilization}},
    author       = {Black, Eric D},
    year         = 2001,
    journal      = {American Journal of Physics},
    volume       = 69,
    number       = 1,
    pages        = {79--87},
    doi          = {10.1119/1.1286663},
    isbn         = {doi:10.1119/1.1286663},
    issn         = {0002-9505}
}

@article{Tao:21,
    title        = {
        Power coupling losses for misaligned and mode-mismatched higher-order
        Hermite--Gauss modes
    },
    author       = {Liu Tao and Jessica Kelley-Derzon and Anna C. Green and Paul Fulda},
    year         = 2021,
    month        = {Jun},
    journal      = {Opt. Lett.},
    publisher    = {Optica Publishing Group},
    volume       = 46,
    number       = 11,
    pages        = {2694--2697},
    doi          = {10.1364/OL.426999}
}

@article{ONeil2000,
    title        = {
        {Mode transformations in terms of the constituent Hermite–Gaussian or
        Laguerre–Gaussian modes and the variable-phase mode converter}
    },
    author       = {O'Neil, Anna T. and Courtial, Johannes},
    year         = 2000,
    month        = {jul},
    journal      = {Optics Communications},
    volume       = 181,
    number       = {1-3},
    pages        = {35--45},
    doi          = {10.1016/S0030-4018(00)00736-7},
    issn         = {00304018}
}

@article{PhysRevD.111.062002,
    title        = {Advanced LIGO detector performance in the fourth observing run},
    author       = {Capote, E. and Jia, W. and Aritomi, N. and Nakano, M. and others},
    year         = 2025,
    month        = {Mar},
    journal      = {Phys. Rev. D},
    publisher    = {American Physical Society},
    volume       = 111,
    pages        = {062002},
    doi          = {10.1103/PhysRevD.111.062002},
    issue        = 6,
    numpages     = 30
}

@article{VirgoCollaboration:25,
    title        = {
        Optical characterization of the Advanced  Virgo gravitational wave
        detector for the O4 observing run
    },
    author       = {Virgo Collaboration},
    year         = 2025,
    month        = {Jun},
    journal      = {Appl. Opt.},
    publisher    = {Optica Publishing Group},
    volume       = 64,
    number       = 17,
    pages        = {4710--4726},
    doi          = {10.1364/AO.555312}
}

@article{PhysRevD.101.102005,
    title        = {
        Analysis and visualization of the output mode-matching requirements for
        squeezing in Advanced LIGO and future gravitational wave detectors
    },
    author       = {
        Perreca, Antonio and Brooks, Aidan F. and Richardson, Jonathan W. and
        T{\"o}yr{\"a}, Daniel and Smith, Rory
    },
    year         = 2020,
    month        = {May},
    journal      = {Phys. Rev. D},
    publisher    = {American Physical Society},
    volume       = 101,
    pages        = 102005,
    doi          = {10.1103/PhysRevD.101.102005},
    issue        = 10,
    numpages     = 14
}

\section{End Matter}
\subsection{Derivation of the astigmatic modal decomposition}
Equation~\eqref{eq:wideeq} can be derived as Taylor expansion of an astigmatic Gaussian profile on its waist radius, $w_{0,x'}$ and $w_{0,y'}$, and waist positions, $z_{0,x'}$ and $z_{0,y'}$. 
We start the calculation in the internal frame of the beam $\{x',y'\}$. Here the amplitude profile,$\Psi^\text{(oa)}(x', y')$, can be written as the product of two bi-dimensional Gaussian modes:
\begin{gather} 
    \Psi^\text{(oa)}(x',y',z) = u_{0,x'}(x',z) u_{0,y'}(y', z) 
\end{gather}
of the same form:
\begin{gather}
\label{eq:Gauss2d}
    u_{0,\tau}(\tau, z) = 
    \sqrt[4]{\frac{2}{\pi}}
    \sqrt{\frac{e^{i\Delta\psi_{\tau}(z)}}{w_{\tau}(z)}}
    e^{-\tfrac{\tau^2}{w_{\tau}^{2}(z)}-\tfrac{i k \tau^2}{2 R_{\tau} (z)}}
\end{gather}
where $\tau$ is either $x'$ or $y'$. As for the three-dimensional Gaussian mode, the beam shape of the $\tau$ component is described by the beam size radius, $w_{\tau}(z)$ and the beam radius of curvature $R_{\tau}(z)$. Moreover, we can define the Gouy phase component $\Delta\psi_{\tau}(z)$ as the phase delay accumulated with respect to the plane wave propagation. These three bi-dimensional parameters are completely defined by the position $z_{0,\tau}$and the size $w_{0,\tau}$ of the bi-dimensional beam waist:
\begin{gather}
    w_{\tau}(z) = w_{0, \tau}\sqrt{1+\left(\frac{z-z_{0,\tau}}{{z}_{R,\tau}}\right)^2} \label{eq:waist} \\
    R_{\tau}(z) = (z-z_{0,\tau})\left(1+\left(\frac{{z}_{R,\tau}}{z-z_{0,\tau}}\right)^2\right) \label{eq:RadiusOfCurvature} \\
    \Delta\psi_{\tau}(z) = \arctan\left(\frac{z-z_{0,\tau}}{{z}_{R,\tau}}\right) \label{eq:gouyPhase}
\end{gather}
where ${z}_{R, \tau} = \pi w_{0,\tau}^{2}/{\lambda}$ is the Rayleigh range of the $\tau$ component and $\lambda$ the wavelength of the laser beam. 

The two components $u_{0, x'}(x',w_{0,x'}, z_{0,x'})$ and $u_{0, y'}(y',w_{0,y'}, z_{0,y'})$ can be treated separately. For each transverse direction $\tau = x', y'$, the mode is expanded to first order in waist-size and waist-position mismatch:
\begin{equation}\label{eq:TalyorBiDim}
\begin{aligned}
u_{0, \tau}(&\tau,w_{0,\tau}, z_{0,\tau}) \simeq  
                             u_{0, \tau}(\tau,\hat{w}_{0}, \hat{z}_{0}) + \\
      &\delta w_{0,\tau} \, \partial_{w_0}\! u_{0, \tau}(\tau,\hat{w}_{0}, \hat{z}_{0}) + 
      \delta z_{0,\tau} \, \partial_{z_0}\! u_{0, \tau}(\tau,\hat{w}_{0}, \hat{z}_{0})
\end{aligned}
\end{equation}

The derivative $\partial_{w_0} u_{0}(\tau,\hat{w}_{0}, \hat{z}_{0})$  and $\partial_{z_0} u_{0}(\tau,\hat{w}_{0}, \hat{z}_{0})$ can be written as
\begin{gather}
\partial_{w_0} u_{0, \tau} = (\sqrt{2}\, \hat{w}_{0})^{-1}  \, u_{2, \tau}(\tau,\hat{w}_{0}, \hat{z}_{0}) \label{eq:w0Tayl} \\
\partial_{z_0} u_{0, \tau} = i (\sqrt{2}\, 2\hat{z}_{R})^{-1}  \, u_{2, \tau}(\tau,\hat{w}_{0}, \hat{z}_{0})\label{eq:z0Tayl}
\end{gather}
in which $\hat{w}_{0}$ is the cavity waist radius and $\hat{z}_{R} = \pi \hat{w}_{0}^2/\lambda$ is the cavity Rayleigh length, and 
\begin{multline}
  u_{2, \tau}(\tau,\hat{w}_{0}, \hat{z}_{0})  =
  \frac{1}{2\sqrt{2}} 
  \sqrt[4]{\frac{2}{\pi}}
  \text{H}_{2}\left(\frac{\sqrt{2}\tau}{w_{\tau}}\right) \\
  \sqrt{ \frac{e^{i5 \Delta\psi_{\tau}(z)}}{w_{\tau}(z)}} 
  e^{-\tfrac{\tau^2}{w_{\tau}^{2}(z)}-\tfrac{i k \tau^2}{2 R_{\tau} (z)}}
\end{multline}
is the bi-dimensional second order Hermite-Gauss Mode.

The bi-dimensional results are extended to the three-dimensional case combining Eqs.~[\eqref{eq:w0Tayl}, \ref {eq:z0Tayl}] into Eq.~\eqref{eq:TalyorBiDim} leading to 
\begin{equation}
\begin{aligned}
\Psi^\text{(oa)}(x',y',z) &\simeq U_{00}(x',y',z) \\
&+ \frac{1}{\sqrt{2}} \left(\frac{\delta w_{0, x'}}{\hat{w}_{0}} + i \frac{\delta z_{0, x'}}{2\hat{z}_{R}}\right)\, \text{HG}_{20}(x',y',z) \\
&+ \frac{1}{\sqrt{2}}\left(\frac{\delta w_{0, y'}}{\hat{w}_{0}} + i \frac{\delta z_{0, y'}}{2\hat{z}_{R}} \right)\,  \text{HG}_{02}(x',y',z)
\end{aligned} \label{eq:AstiMM}
\end{equation}
where
$\text{HG}_{nm}(x',y',z) = u_{n}(x',z|\hat{w}_{0},\hat{z}_{0}) u_{m}(y',z|\hat{w}_{0},\hat{z}_{0})$
is a three-dimensional Hermite-Gauss Mode of the linear cavity. Similar results can be obtained by estimating the coupling coefficient described in \cite{Tao:21}.

By using the conversion rule described in \cite{ONeil2000}, Eq.~\eqref{eq:AstiMM} we can replace the two Hermite-Gauss modes as:
\begin{gather}
\label{eq:conversionRule}
    \frac{\text{HG}_{20} +  \text{HG}_{02} }{\sqrt{2}} = \text{LG}_{10} \quad\text{and}\quad  \frac{\text{HG}_{20} -  \text{HG}_{02} }{\sqrt{2}} = \text{HG}_{11}^{45},
\end{gather}
After that, we can generalize the equation to an arbitrary reference system, $(x, y)$ rotated by an angle $\theta$ with respect to the astigmatic beam one, $(x', y')$, by applying the rotation $ x' = x \cos(\theta) + y \sin(\theta) $ and $ y' = y \cos(\theta) - x \sin(\theta) $. This transformation affects only the $\text{HG}_{11}^{45}$
\begin{equation}\label{eq:rotationHG11}
\begin{aligned}
    \text{HG}^{45}_{11}(x',y') =  \cos(2\theta) &\text{HG}_{11}^{45}(x,y)\\ &+ \sin(2\theta)\text{HG}_{11}(x,y) 
\end{aligned}
\end{equation}
Combining Eqs.~[\eqref{eq:conversionRule},~\eqref{eq:rotationHG11}] in Eq.~\eqref{eq:AstiMM}, we can obtain Eq.~\eqref{eq:wideeq}.

\subsection{Estimation of the astigmatic mismatch parameters}

The parameters introduced in Eqs.~\eqref{eq:ParmMMSpher} and \eqref{eq:ParmMMAstig} are estimated by comparing the cavity eigenmode with the profile of the input beam.

The cavity mode is inferred from the cavity geometry. For the symmetric cavity used in the experiment, the waist size is given by~\cite{Hodgson1997}
\begin{gather}
    \left(w_{0}^{\mathrm{(cav)}}\right)^2
    =
    \frac{\lambda L_{\mathrm{cav}}}{2\pi}
    \sqrt{\frac{1+g}{1-g}},
\end{gather}
where $g=1-L_{\mathrm{cav}}/R_{\mathrm{cav}}$, $L_{\mathrm{cav}}=85~\mathrm{cm}$ is the cavity length, and $R_{\mathrm{cav}}=100~\mathrm{cm}$ is the radius of curvature of both cavity mirrors.

The input-beam profile is measured with a calibrated CCD camera by recording the transverse intensity distribution
\begin{gather}
    I^{\mathrm{(input)}}(x,y,z)=\left|\Psi^{\mathrm{(input)}}(x,y,z)\right|^2 .
\end{gather}
The camera is placed at different longitudinal positions $z_i$ along the beam path. During these measurements, the CCD intercepted the beam and therefore prevented it from circulating in the cavity. In this way, the recorded images corresponded to the incoming beam rather than to the resonant cavity mode.

At each longitudinal position $z_i$, the CCD records the transverse intensity distribution of the beam. Its software identifies the $I=I_{\max}e^{-2}$ contour of the transverse intensity distribution, and interpolates it with an elliptical curve
\begin{multline}
    \frac{[(x_w-x_0)\cos(\theta)+(y_w-y_0)\sin\theta]^2}{w_{x'}^2(z_i)} \\
    + \frac{[(y_w-y_0)\cos\theta-(x_w-x_0)\sin\theta]^2}{w_{y'}^2(z_i)}= 1,
\end{multline}
providing the beam radii $w_{x'}(z_i)$ and $w_{y'}(z_i)$, as well as the orientation angle $\theta$. The two datasets $w_{x'}(z)$ and $w_{y'}(z)$ are independently fitted with Eq.~\ref{eq:waist} to determine the waist positions $z_{0,x'}$, $z_{0,y'}$ and waist sizes $w_{0,x'}$, $w_{0,y'}$. The differential waist-position mismatch is then reconstructed as
\begin{equation}
    \eta=\frac{\delta z_{0,x'}-\delta z_{0,y'}}{4\hat z_R} =\frac{z_{0,x'}-z_{0,y'}}{4\hat z_R},
\end{equation} 
where $\hat z_R$ is determined from the cavity geometry. The value of $\eta$ reported in Fig.~\ref{fig:OpticalSetup}(e) is therefore obtained from the beam-profile measurements, independently of the QPD sensing signal. Similar approach was used to estimate the other parameters $\alpha$, $\beta$ and $\gamma$.

\subsection{Photodetector modeling in \textit{Finesse} }

In \textit{Finesse}, the optical field is represented as a superposition of Hermite-Gauss modes,
\begin{equation}
E(x,y) = \sum_{n,m} a_{nm}\, u_{nm}(x,y),
\end{equation}
where $a_{nm}$ are the complex modal amplitudes and $u_{nm}(x,y)$ are the orthonormal spatial mode functions. 
Within this framework, the action of photodetectors can be interpreted as a measurement of the optical power arising from the interference of all modal components, leading to a general expression for the detected signal of the form
\begin{equation}
S \propto \sum_{n,m}\sum_{n',m'} a_{nm} a^{*}_{n'm'}\, K_{nm,n'm'}.
\end{equation}
where the kernel 
\begin{equation}
K_{nm,n'm'} = \iint w(x,y)\, u_{nm}(x,y)\, u^{*}_{n'm'}(x,y)\, dx\,dy,
\end{equation}
is defined by the spatial response of the detector, $w(x,y)$.

Accordingly, in \textit{Finesse 3}, the photodetector response is specified via a dictionary that maps each mode pair $[(n,m),(n',m')]$ to the corresponding coupling coefficient $K_{nm,n'm'}$. These coefficients are numerically evaluated from the chosen spatial weighting function $w(x,y)$.

For a standard photodiode, the response is uniform over the entire transverse plane, $ w(x,y)=1 \quad \forall, x,y \in \mathbb{R}, $. The orthonormality of the Hermite-Gauss basis implies $ \iint u_{nm}(x,y)\, u^{*}_{n'm'}(x,y)\, dx\,dy = \delta_{nn'}\delta_{mm'}$, so the detected signal reduces to $ S \propto \sum_{n,m} |a_{nm}|^2$ which signal depends only on the modal power content and rejects the beat term between different transverse modes.

In case of the QPD, we compute the coupling tensor $K_{nm,n'm'}$ by evaluating the contribution of each quadrant separately by defining the weight function  as
\begin{equation}
w_{i}(r, \varphi) = \left\{
\begin{aligned}
        &1 \quad \varphi \in [k\cdot 90^\circ, (k+1)\cdot 90^\circ]\\
        &0 \quad \text{elsewhere} 
    \end{aligned}
    \right.
\end{equation}
in which $k=0,1,2,3$ for $i=\mathrm{B,D,C,A}$, and combining the kernels through the linear relation
$
K_{tot} = K_{\mathrm{A}} + K_{\mathrm{D}} - K_{\mathrm{B}} - K_{\mathrm{C}}$. The QPD orientation is define by adding an offset to the weight function $ w_{i,\theta}(r, \varphi) = w_{i}(r, \varphi +\theta)$.

Following a parsimonious approach, the sub-kernels are evaluated numerically over a finite radial domain, and the Hermite-Gauss expansion is truncated at indices $n,m,n',m' \leq 4$.
\end{document}